\documentclass[11pt]{article}

\usepackage[margin=1in]{geometry}
\usepackage[T1]{fontenc}
\usepackage{lmodern}
\usepackage{amsmath,amssymb,amsthm}
\usepackage{graphicx}
\usepackage{booktabs}
\usepackage{caption}
\usepackage{subcaption}
\usepackage{tikz}
\usetikzlibrary{arrows.meta,positioning}
\usepackage[hidelinks]{hyperref}
\usepackage{algorithm}
\usepackage{algpseudocode}

\newtheorem{theorem}{Theorem}[section]
\newtheorem{definition}[theorem]{Definition}
\newtheorem{lemma}[theorem]{Lemma}
\newtheorem{conjecture}[theorem]{Conjecture}

\newcommand{\PI}{\operatorname{PI}}
\newcommand{\emptyword}{\varepsilon}
\newcommand{\DOW}{\mathrm{DOW}}
\title{Pattern Recurrence Indices of Double Occurrence Words}
\author{Tristan Cohen-Rider, Manda Riehl, and Kaelin Wang Hu \\ Rose-Hulman Institute of Technology}
\date{}

\begin{document}
\maketitle

\begin{abstract}
Double occurrence words (DOWs) arise naturally in models of gene rearrangement in the ciliate \textit{Oxytricha trifallax}, where scrambled micronuclear DNA is reorganized into functional genes during macronuclear development. We study the pattern recurrence index of a DOW, which is the minimum number of repeat and return reductions required to obtain the empty word. We prove that an optimal reduction sequence can always be chosen using only maximal reductions, allowing us to restrict the search space of an exact algorithm without losing optimality. Using this result, we compute the pattern recurrence indices of DOWs up to size $9$ and examine randomly sampled DOWs up to size $24$. Our computational results suggest approximately linear growth in the mean pattern recurrence index. As well, we investigate a
greedy algorithm and investigate its performance relative to optimality as the size of the DOW increases. Finally, we conjecture a cubic expression for the number of leximin DOWs with pattern recurrence index two.
\end{abstract}

\section{Introduction}

The ciliate \textit{Oxytricha trifallax} provides a biological motivation for studying sequences where each symbol occurs exactly twice. During the development of a functional macronuclear genome, approximately 90\% of the micronuclear DNA is deleted, and the remaining DNA segments are reordered to form functional genes \cite{chen2014}. Short matching DNA sequences, called pointers, occur at the boundaries of segments that are joined. By assigning a symbol to each pointer and recording their order in the micronuclear DNA, we get a double occurrence word (DOW) \cite{burns2016}. Burns et al. found that nested combinations of repeat and return patterns describe around 96.4\% of the scrambled micronuclear contigs they studied \cite{burns2016}.

Several measures on the complexity of double occurrence words have been studied. Arredondo introduced the nesting index, which considers simultaneous removal of maximal repeat and return patterns and individual symbols \cite{arredondo2014}. Jonoska et al. studied more general pattern reductions and distances between words \cite{jonoska2017}. We focus on the pattern recurrence index studied by Nabergall \cite{nabergall2017}, which is the minimum number of repeat and return reductions that are needed to get to the empty word. Nabergall has established bounds on the pattern recurrence index for certain families of DOWs and compared pattern indices of highly scrambled biological sequences with those of randomly generated words.

While one can find the pattern recurrence index by checking all possible sequences of reductions, the number of said sequences grows fast as the size of the DOW gets large. As such, we examine the structure of optimal reduction sequences to determine which reductions are necessary to consider. We prove that searching only over maximal reductions is sufficient to find an optimal sequence, which allows us to reduce the search space. We also investigate if just choosing maximal reductions greedily is sufficient to obtain near-optimal reduction sequences. Our now improved exact algorithm lets us compute the pattern recurrence indices of larger DOWs allowing for us to investigate their distribution. From this we observe a relationship among the DOWs with pattern recurrence index two, leading to a conjecture on the number of such DOWs.

\section{Definitions}\label{sec:definitions}
Let $\Sigma=\mathbb{Z}^+$ and let $\Sigma^*$ denote the set of finite words over $\Sigma$. A \emph{double occurrence word} (DOW) is a word $w$ where every symbol $s$ that occurs in $w$, $s$ occurs exactly twice in $w$ \cite{arredondo2014,nabergall2017}. We define the \emph{size} of a DOW $w$ to be the number of distinct symbols in $w$ and the \emph{length} of $w$ to be the total number of symbols. Thus, a DOW of size $n$ has length $2n$. For example, the words $112233$ and $123321$ both have size $3$ and length $6$. We denote the empty word by $\emptyword$, which has both size and length zero.

For a word $\alpha=a_1\cdots a_k$, denote $\alpha^R=a_k\cdots a_1$. A nonempty word $\alpha$ is a \emph{repeat pattern} of a DOW $w$ if
\[
w=u\alpha v\alpha z,
\]
and a \emph{return pattern} if
\[
w=u\alpha v\alpha^R z,
\]
for some (possibly empty) words $u,v,z\in\Sigma^*$ \cite{jonoska2017,nabergall2017,cruz2020}. For example, the word $12341234$ contains the repeat pattern $1234$, while the word $12344321$ contains the return pattern $1234$. Another example is that the word $123312$ contains the repeat pattern $12$, with the word $33$ between its two occurrences.

A \emph{reduction} by $\alpha$ deletes the two occurrences of $\alpha$ (or $\alpha$ and $\alpha^R$ in the case of a return) and concatenates the remaining pieces. The resulting word is $uvz$. Since each symbol removed by a reduction is removed twice, reductions will preserve being a DOW. We denote
\[
w\xrightarrow{\alpha}w'
\]
when $w'$ is obtained by a reduction on $w$ by $\alpha$, or $w\longrightarrow w'$ when the pattern being removed is not specified.

A \emph{reduction sequence} of a DOW $w$ is a sequence of DOWs $w_0,w_1,\ldots,w_t$ such that $w_0=w$, $w_t=\emptyword$, and $w_{i+1}$ is obtained from $w_i$ by a single reduction for every $0\leq i<t$. We write such a sequence as
\[
w=w_0\longrightarrow w_1\longrightarrow\cdots
\longrightarrow w_t=\emptyword.
\]
The length of a reduction sequence is simply the number of reductions in the sequence, $t$. For example, the word $w=12234341$ can be reduced by the repeat pattern $34$ and then by the return pattern $12$, giving the reduction sequence
\[
12234341\xrightarrow{34}1221
\xrightarrow{12}\emptyword.
\]
This reduction sequence has length two.

\begin{definition}[\cite{nabergall2017}]
The \emph{pattern recurrence index} of a DOW $w$ is the minimum length of a reduction sequence of $w$. That is,
\[
\PI(w)=\min\bigl\{
t\geq 0:
w=w_0\longrightarrow w_1\longrightarrow\cdots
\longrightarrow w_t=\emptyword
\bigr\}.
\]
In particular, $\PI(\emptyword)=0$.
\end{definition}

A reduction sequence of $w$ is \emph{optimal} if its length is $\PI(w)$. For a DOW of size $n\geq1$, we have
\[
1\leq\PI(w)\leq n,
\]
as at least one reduction is needed to obtain the empty word, and by removing one symbol at a time, we use $n$ reductions. The reduction sequence of $12234341$ given above is optimal with length $2$ as $12234341$ is neither a repeat nor a return word, meaning $\PI(12234341)>1$, and thus $\PI(12234341)=2$.

\begin{definition}
An occurrence of a repeat or return pattern in a DOW $w$ is \emph{maximal} if its two blocks are not contained in the corresponding blocks of a strictly larger repeat or return pattern of $w$. A \emph{maximal reduction} is a reduction by a maximal pattern occurrence \cite{fajardo2023}.
\end{definition}

For example, in the word $12341234$, the repeat pattern $12$ is not maximal as both of its occurrences can be extended to obtain the larger repeat pattern $1234$. Similarly, in the word $12344321$, the return pattern $23$ is not maximal as it is contained in the larger return pattern $1234$. For both of these words $1234$ is maximal. Another example is given by the word $12344231$ in which the maximal patterns are $1$, $23$, and $4$.

\begin{definition}
A \emph{maximal reduction sequence} is a reduction sequence in which every reduction is maximal in the word to which it is applied.
\end{definition}

A maximal reduction sequence is not necessarily optimal. The DOW $w=121323$ only has individual symbol reductions at first (all of which are maximal). Reducing by $2$ gives the maximal reduction sequence
\[
121323\xrightarrow{2}1133
\xrightarrow{1}33
\xrightarrow{3}\emptyword,
\]
with length three. However, reducing by $1$ gives the maximal reduction sequence
\[
121323\xrightarrow{1}2323
\xrightarrow{23}\emptyword,
\]
with length two. Since $121323$ cannot be reduced to the empty word in a single reduction, the sequence reducing by $1$ first is an optimal sequence and the sequence reducing by $2$ first is not optimal. Thus, the choice of which maximal reductions are taken affects the length of the resulting reduction sequence.

\section{Optimal reductions}\label{sec:algorithm}

Consider the directed graph $G_w$, where the vertices correspond to the DOWs reachable from $w$ and the directed edges correspond to single reductions. That is to say, for two words $w_1,w_2\in V(G_w)$, $w_1w_2\in E(G_w)$ if and only if $w_1\longrightarrow w_2$. Since each reduction removes at least one symbol, $G_w$ is acyclic. Every reduction sequence of $w$ corresponds to a directed path from $w$ to $\emptyword$, where the length of the path is the number of reductions performed. Conversely, every directed path from $w$ to $\emptyword$ corresponds to a reduction sequence. Thus, finding the pattern recurrence index of a DOW is equivalent to finding a shortest directed path from $w$ to $\emptyword$,
\[
    \PI(w)=d_{G_w}(w,\emptyword).
\]
Since every edge corresponds to a reduction, a breadth-first search (BFS) will find the pattern recurrence index as soon as it first reaches the empty word \cite{cormen2009}. To analyze the complexity of this search, we first bound the number of vertices in $G_w$.

\begin{lemma}\label{lem:states}
For a DOW $w$ of size $n$, the graph $G_w$ contains at most
$2^n$ vertices.
\end{lemma}
\begin{proof}
Every reachable word is obtained by deleting a subset of the symbols of $w$ without changing the order of the remaining symbols. As reductions only delete pairs of occurrences, each subset of the original $n$ symbols determines at most one reachable word. There are $2^n$ such subsets, so $G_w$ contains at most $2^n$ vertices.
\end{proof}

Consequently, a breadth-first search that records previously visited words will examine at most $2^n$ words. At each word, we can identify all possible reductions in $O(n^2)$ time by considering all symbols and checking if their corresponding occurrences form repeat or return patterns. However, many of these reductions are unnecessary when computing the pattern recurrence index. We show that a nonmaximal reduction can always be extended to a maximal reduction without sacrificing optimality. To do this, we first show that deleting both occurrences of an arbitrary symbol cannot increase the pattern recurrence index.

\begin{lemma}\label{lem:deletion}
Let $w$ be a DOW and let $x$ be a symbol appearing in $w$. If $w'$ is obtained by deleting both occurrences of $x$ from $w$, then
\[
    \PI(w')\leq \PI(w).
\]
\end{lemma}

\begin{proof}
Let $w=w_0\to w_1\to\cdots\to w_k=\emptyword$ be an optimal reduction sequence for $w$, so that $k=\PI(w)$. For each $0\leq i\leq k$, let $w_i'$ be the word obtained by deleting both occurrences of $x$ from $w_i$, if they are present.

Consider any reduction $w_i\to w_{i+1}$ by a pattern $P$. If $x$ does not appear in $P$, then the same reduction can be performed on $w_i'$, giving $w_{i+1}'$. If $x$ appears in $P$, then deleting $x$ from $P$ gives a pattern $P'$ which is still a repeat or return, provided
$P'$ is nonempty. Thus, $w_i'\to w_{i+1}'$ is a valid reduction whenever $P'$ is nonempty. If $P'$ is empty, then $w_i'=w_{i+1}'$ and no reduction is needed.

Therefore, each reduction in the original sequence corresponds to either one reduction or no reduction in the sequence of modified words. By performing only those steps for which $w_i'\neq w_{i+1}'$, we obtain a valid reduction sequence from $w'$ to $\emptyword$ using at most $k$ reductions. Hence,
\[
    \PI(w')\leq k=\PI(w).
\]
\end{proof}

\begin{theorem}\label{thm:maximal}
For every DOW $w$, there exists an optimal reduction sequence from $w$ to $\emptyword$ consisting entirely of maximal reductions.
\end{theorem}

\begin{proof}
We proceed by induction on the size $n$ of $w$. For $n=0$, the result holds.

Now suppose the result holds for all DOWs of size less than $n$, and let $w$ be a DOW of size $n$. Consider an optimal reduction sequence beginning with a reduction by some pattern $P$.

If this reduction is maximal, we are done with the first step. Otherwise, $P$ can be extended on either end by some symbol $x$ to form a longer repeat or return pattern $Px$ or $xP$. Let $u$ be the word obtained by reducing $w$ by $P$, and let $v$ be the word obtained by reducing $w$ by the extended pattern.

Observe that $v$ is precisely the word obtained by deleting both occurrences of $x$ from $u$. By Lemma~\ref{lem:deletion},
\[
    \PI(v)\leq\PI(u).
\]
Since the original reduction was the first step of an optimal sequence,
\[
    \PI(w)=1+\PI(u).
\]
On the other hand, reducing $w$ to $v$ gives
\[
    \PI(w)\leq 1+\PI(v).
\]
Combining these inequalities, we obtain
\[
    \PI(w)=1+\PI(v).
\]
Thus, extending the first reduction preserves optimality.

If the extended reduction is not maximal, we may repeat this argument. Since each extension removes at least one additional symbol, this process must terminate at a maximal reduction.

Let $s$ now denote the word obtained after this maximal reduction. Since $s$ has size less than $n$, the inductive hypothesis guarantees an optimal reduction sequence from $s$ to $\emptyword$ consisting of maximal reductions. Prepending our maximal reduction of $w$ gives an optimal sequence from $w$ to $\emptyword$ consisting entirely of maximal reductions.
\end{proof}

Thus, by Theorem~\ref{thm:maximal}, we only need to consider maximal reductions in a BFS to find the pattern recurrence indices. So, on each word we construct an array storing the position of the other occurrence of each symbol. Then we iterate through the word and extend each repeat or return as far as possible until we reach a maximal pattern. Once a pattern can no longer be extended, we record the maximal reduction and continue from the next unexamined position. We never need to return to positions already considered as any reduction beginning at those positions would be contained in a maximal reduction already found. This improves the time required to identify the possible reductions at each word from $O(n^2)$ to $O(n)$. As well, restricting the search to maximal reductions can decrease the number of reachable words that need to be considered. Although the upper bound of $2^n$ from Lemma~\ref{lem:states} still applies, the number of vertices visited is less in practice. This gives an overall runtime of $O(n2^n)$ now. Figure~\ref{fig:maximalgraph} illustrates the effect of this restriction for the DOW $32414231$. There are many possible initial reductions, but only two of these are maximal.
\begin{figure}[htbp]
\centering

\begin{subfigure}{\textwidth}
\centering
\begin{tikzpicture}[
    >=Stealth,
    every node/.style={font=\small}
]

\node (w) at (0,2) {$32414231$};

\node (a) at (-6,0) {$241421$};
\node (b) at (-4,0) {$341431$};
\node (c) at (-2,0) {$321231$};
\node (d) at (0,0) {$4141$};
\node (e) at (2,0) {$3131$};
\node (f) at (4,0) {$11$};
\node (g) at (6,0) {$324423$};

\draw[->,gray] (w) -- node[left] {$3$} (a);
\draw[->,gray] (w) -- node[left] {$2$} (b);
\draw[->,gray] (w) -- node[left] {$4$} (c);
\draw[->,gray] (w) -- node[left] {$32$} (d);
\draw[->,gray] (w) -- node[right] {$24$} (e);
\draw[->,thick] (w) -- node[right] {$324$} (f);
\draw[->,thick] (w) -- node[right] {$1$} (g);

\end{tikzpicture}
\caption{All possible initial reductions. Maximal reductions
are indicated by bold edges.}
\end{subfigure}

\vspace{0.5cm}

\begin{subfigure}{\textwidth}
\centering
\begin{tikzpicture}[
    >=Stealth,
    every node/.style={font=\small}
]

\node (w) at (0,3) {$32414231$};
\node (a) at (-2,1.5) {$11$};
\node (b) at (2,1.5) {$324423$};
\node (e) at (0,0) {$\emptyword$};

\draw[->,thick] (w) -- node[above left] {$324$} (a);
\draw[->,thick] (w) -- node[above right] {$1$} (b);
\draw[->,thick] (a) -- node[below left] {$1$} (e);
\draw[->,thick] (b) -- node[below right] {$324$} (e);

\end{tikzpicture}
\caption{The complete reachable graph using only maximal
reductions.}
\end{subfigure}

\caption{Comparison of unrestricted and maximal reductions
for the DOW $32414231$.}
\label{fig:maximalgraph}
\end{figure}

\section{Computational methods}\label{sec:methods}
Having now established that by searching over maximal reductions we preserve optimality, we investigate the pattern recurrence indices of DOWs computationally. We are interested in the distribution of pattern recurrence indices and try to identify relationships between said distribution and the size of the DOWs. As well, we investigate whether greedily choosing maximal reductions will produce near-optimal reduction sequences.

\subsection{Generating double occurrence words}

Notice that two DOWs have the same pattern recurrence index if one can be obtained from the other by a permutation of the symbols. This follows as relabeling the symbols will preserve all repeat and return patterns as well as all possible reduction sequences. Thus, we consider such words to belong to the same equivalence class, representing each equivalence class by its lexicographically least word. We refer to these representatives as \emph{leximin DOWs} \cite{cruz2020,fajardo2023}. For example, the DOWs $32414231$ and $12343214$ belong to the same equivalence class with $12343214$ being the representative of this class. Let $\DOW_n$ denote the set of DOWs over the alphabet $\{1,\ldots,n\}$ in which each symbol appears exactly twice. Then
\[
    |\DOW_n|=\frac{(2n)!}{2^n},
\]
since the $2n$ positions can be permuted and swapping the two occurrences of any symbol does not produce a new word. Each equivalence class has exactly $n!$ labeled members, so the number of leximin DOWs of size $n$ is 
\begin{equation}\label{eq:classcount}
    \frac{(2n)!}{2^n n!}=(2n-1)!!.
\end{equation}
So, with $n=9$ there are $34{,}459{,}425$ leximin DOWs, compared with $12{,}504{,}636{,}144{,}000$ labeled DOWs. So by restricting ourselves to leximin DOWs we decrease the number of words that need to be examined without changing the distribution of pattern recurrence indices.

For smaller DOWs, we generate every leximin DOW. As the size of the DOW increases, exhaustive enumeration becomes computationally expensive, and so we instead use random sampling for larger DOWs \cite{nabergall2017}. To generate a random DOW of size $n$, we randomly permute its $2n$ positions using the C++ function \texttt{std::shuffle} with the 64-bit Mersenne Twister pseudorandom number generator \cite{matsumoto1998,nishimura2000}. Each labeled arrangement has the same probability of being generated. Furthermore, since each equivalence class contains exactly $n!$ labeled DOWs, this induces a uniform distribution over the leximin DOWs of size $n$. We sample with replacement, allowing the same DOW, or an equivalent DOW under relabeling, to appear multiple times.

We exhaustively examine all leximin DOWs of sizes $2$ through $9$. For each size from $10$ through $19$, we sample $50{,}000$ DOWs, and for each size from $21$ through $24$, we sample $1{,}000$ DOWs. Additionally, we sample $2{,}000{,}000$ DOWs of size $20$ to examine the distribution at this size in greater detail.

\subsection{Computing the pattern recurrence index}

Let $\mathcal{M}(w)$ denote the set of DOWs that can be obtained from $w$ by a single maximal reduction. By Theorem~\ref{thm:maximal},
\[
    \PI(w)=
    \begin{cases}
        0, & w=\emptyword,\\
        1+\displaystyle\min_{v\in\mathcal{M}(w)}\PI(v),
        & w\neq\emptyword.
    \end{cases}
\]

We implement this recurrence using memoization\cite{michie1968}. Once the pattern recurrence index of a DOW has been computed, it is stored so that if the same word is encountered through a different sequence of reductions, its index will not be recomputed. Algorithm~\ref{alg:exact} describes this procedure. 

\begin{algorithm}[htbp]
\caption{Exact computation of the pattern recurrence index}
\label{alg:exact}
\begin{algorithmic}[1]
\Function{ExactPI}{$w$}
    \If{$w=\emptyword$}
        \State \Return $0$
    \EndIf
    \If{$w$ is in the memoization table $T$}
        \State \Return $T[w]$
    \EndIf
    \State $b\gets\infty$
    \For{each $v\in\mathcal{M}(w)$}
        \State $b\gets\min(b,1+\Call{ExactPI}{v})$
    \EndFor
    \State $T[w]\gets b$
    \State \Return $b$
\EndFunction
\end{algorithmic}
\end{algorithm}

Rather than storing the symbols of a DOW as a list of symbols, we represent each DOW as an array where in which each position contains the position of the other occurrence of the corresponding symbol. For example, the DOW $123231$ is represented by the array
\[
    (6,4,5,2,3,1).
\]
This representation is invariant under relabeling. So, if two equivalent DOWs are encountered through different sequences of reductions, they share an entry in the memoization table. The exact algorithm is implemented in C++ and is parallelized across the DOWs being examined. Each thread maintains its own memoization table, which is initially empty for each input DOW. 

\subsection{Randomized greedy algorithm}

Although Theorem~\ref{thm:maximal} establishes that an optimal reduction sequence can be chosen using only maximal reductions, it does not tell us which maximal reduction to choose at each step. So we investigate a greedy algorithm that chooses reductions based solely on the current DOW. At each step, the algorithm identifies the maximal repeat and return patterns containing the greatest number of distinct symbols. If multiple patterns attain this maximum, one is chosen uniformly at random. The selected pattern is removed, and this process is repeated until the empty word is reached. Thus, the greedy algorithm
removes as many symbols as possible at each step without considering the patterns that may form following the reduction.

\begin{algorithm}[htbp]
\caption{Randomized greedy reduction algorithm}
\label{alg:greedy}
\begin{algorithmic}[1]
\Function{Greedy}{$w$}
    \State $g\gets 0$
    \While{$w\neq\emptyword$}
        \State $\mathcal{P}\gets$ maximal patterns of $w$
        \State $\mathcal{L}\gets$ patterns in $\mathcal{P}$
               containing the most symbols
        \State Choose $P\in\mathcal{L}$ uniformly at random
        \State Reduce $w$ by $P$
        \State $g\gets g+1$
    \EndWhile
    \State \Return $g$
\EndFunction
\end{algorithmic}
\end{algorithm}

Let $G(w)$ denote the number of reductions performed by a single instance of the randomized greedy algorithm on $w$. Since every greedy reduction is a valid reduction,
\[
    \PI(w)\leq G(w)\leq n,
\]
for every DOW $w$ of size $n$. For each DOW examined, we compute its pattern recurrence index and perform one run of the randomized greedy algorithm. Comparing these two quantities allows us to investigate how often the greedy algorithm produces an optimal reduction sequence and how many additional reductions it performs when it fails to do so.

\section{Computational results}\label{sec:results}

Using the computational methods described above in Section~\ref{sec:methods}, we now look at the distributions of pattern recurrence indices for DOWs of various sizes. We consider how the mean and standard deviation of these distributions are affected by the size of the DOW. We also look at the performance of the randomized greedy algorithm by comparing the lengths of the reduction sequences it produces with the pattern recurrence indices of the corresponding words as calculated by our improved exact algorithm.

\subsection{Distribution of pattern recurrence indices}

Table~\ref{tab:distribution} gives the frequencies of each pattern recurrence index among all leximin DOWs of sizes $2$ through $9$.

\begin{table}[htbp]
\centering
\caption{Occurrences of each pattern recurrence index $r$
among all leximin DOWs of size $n$.}
\label{tab:distribution}
\scriptsize
\setlength{\tabcolsep}{3.5pt}
\begin{tabular}{r r r r r r r r r r}
\toprule
$n$ & $r=1$ & $r=2$ & $r=3$ & $r=4$ & $r=5$ & $r=6$ & $r=7$ & $r=8$ & $r=9$ \\
\midrule
2 & 2 & 1 & 0 & 0 & 0 & 0 & 0 & 0 & 0 \\
3 & 2 & 12 & 1 & 0 & 0 & 0 & 0 & 0 & 0 \\
4 & 2 & 54 & 48 & 1 & 0 & 0 & 0 & 0 & 0 \\
5 & 2 & 140 & 678 & 124 & 1 & 0 & 0 & 0 & 0 \\
6 & 2 & 284 & 4,453 & 5,397 & 258 & 1 & 0 & 0 & 0 \\
7 & 2 & 500 & 18,128 & 86,971 & 29,059 & 474 & 1 & 0 & 0 \\
8 & 2 & 802 & 55,519 & 716,196 & 1,144,306 & 109,399 & 800 & 1 & 0 \\
9 & 2 & 1,204 & 141,104 & 3,821,701 & 19,537,683 & 10,628,616 & 327,846 & 1,268 & 1 \\
\bottomrule
\end{tabular}
\end{table}

\begin{figure}[htbp]
    \centering

    \begin{subfigure}{0.48\textwidth}
        \centering
        \includegraphics[width=\textwidth]{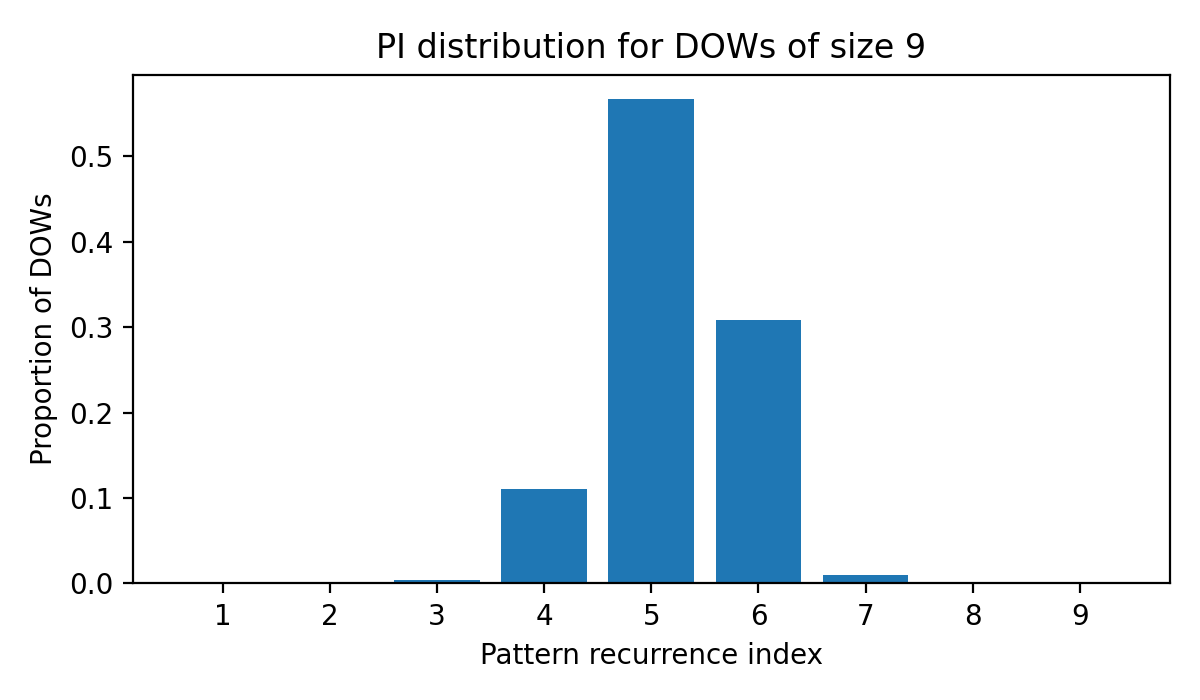}
        \caption{$n=9$ (exhaustive).}
    \end{subfigure}
    \hfill
    \begin{subfigure}{0.48\textwidth}
        \centering
        \includegraphics[width=\textwidth]{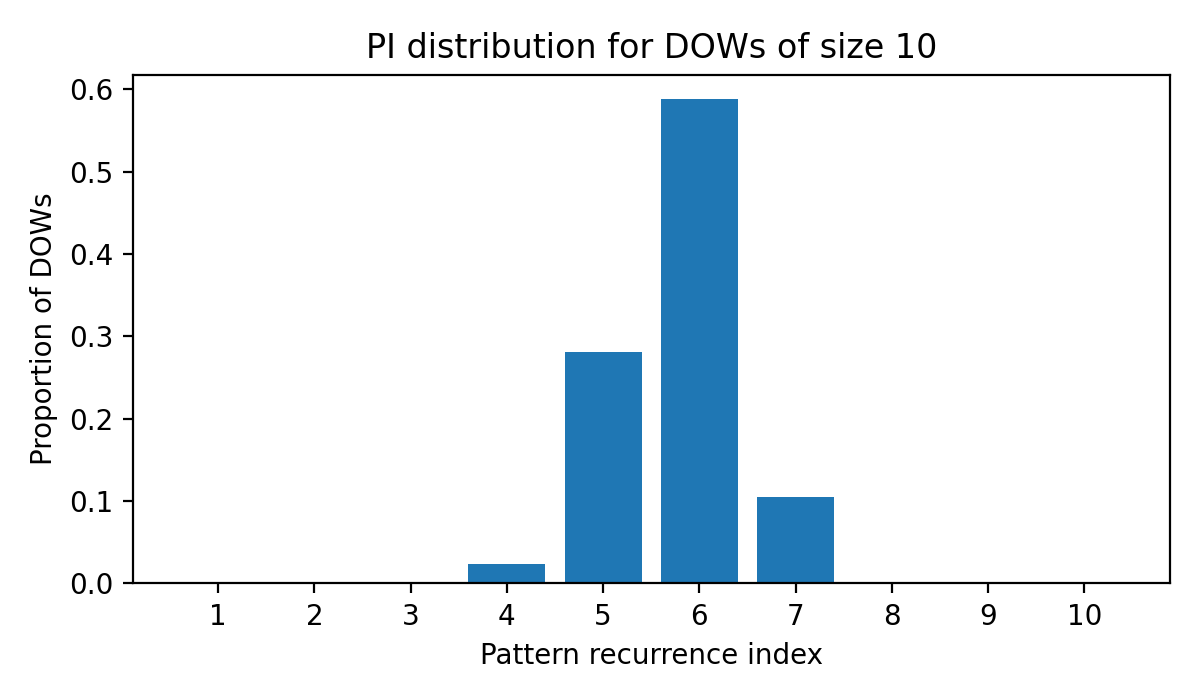}
        \caption{$n=10$ ($50{,}000$ samples).}
    \end{subfigure}

    \medskip

    \begin{subfigure}{0.48\textwidth}
        \centering
        \includegraphics[width=\textwidth]{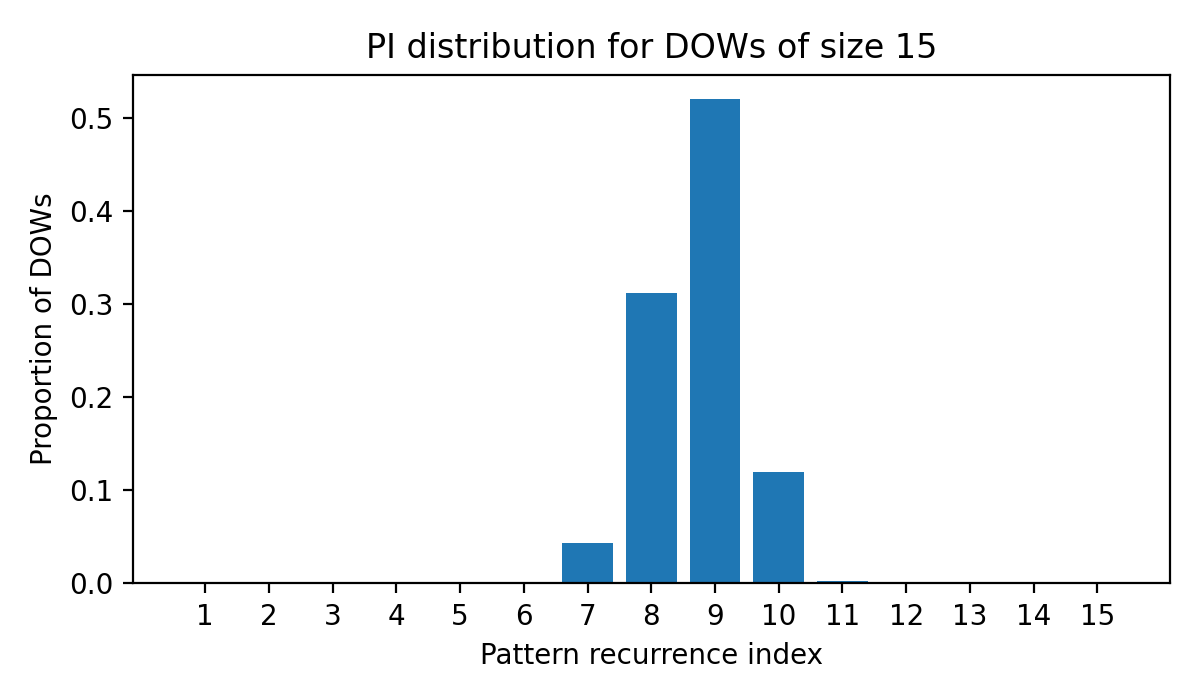}
        \caption{$n=15$ ($50{,}000$ samples).}
    \end{subfigure}
    \hfill
    \begin{subfigure}{0.48\textwidth}
        \centering
        \includegraphics[width=\textwidth]{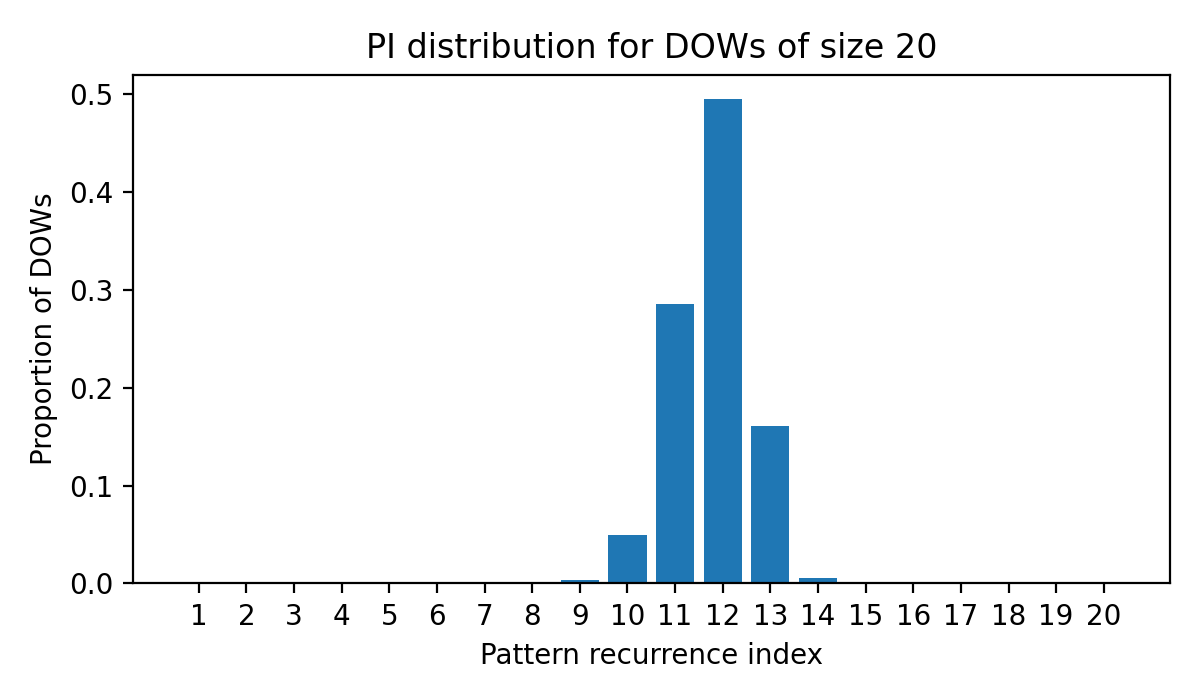}
        \caption{$n=20$ ($2{,}000{,}000$ samples).}
    \end{subfigure}

    \caption{Distributions of pattern recurrence indices
    for DOWs of sizes $9$, $10$, $15$, and $20$.}
    \label{fig:pi_distributions}
\end{figure}

Figure~\ref{fig:pi_distributions} shows the distributions of pattern recurrence indices for DOWs of sizes $9$, $10$, $15$, and $20$. The most frequently occurring pattern recurrence indices for these sizes are $5$, $6$, $9$, and $12$, respectively. In all cases, the  distribution is concentrated around a small range of values, with few DOWs having pattern recurrence indices near either extreme.

\subsection{Mean and standard deviation of the pattern recurrence index}

To investigate how the pattern recurrence index changes with the size of a DOW, let $W_n$ be a uniformly chosen leximin DOW of size $n$. We are interested in the mean and standard deviation of $\PI(W_n)$,
\[
    \mu_n=\mathbb{E}[\PI(W_n)]
    \qquad\text{and}\qquad
    \sigma_n=\sqrt{\operatorname{Var}(\PI(W_n))}.
\]
For DOWs of size up to $9$ we compute these exactly by exhaustion. For larger DOWs, we estimate them by random sampling. As the pattern recurrence index is bounded above by the size of the DOW, we also consider the normalized pattern recurrence index $\PI(W_n)/n$. Its mean and standard deviation are
\[
    \mathbb{E}\left[\frac{\PI(W_n)}{n}\right]
    =\frac{\mu_n}{n}
\]
and
\[
    \sqrt{\operatorname{Var}
    \left(\frac{\PI(W_n)}{n}\right)}
    =\frac{\sigma_n}{n},
\]
respectively. Table~\ref{tab:pi_statistics} gives the observed means and standard deviations for both the pattern recurrence index and the normalized pattern recurrence index.

\begin{table}[htbp]
\centering
\caption{Observed means and standard deviations of the pattern recurrence index and normalized pattern recurrence index. Results for $n\leq9$ are exhaustive, while those for $n>9$ are obtained through random sampling.}
\label{tab:pi_statistics}
\small
\begin{tabular}{rrrrrr}
\toprule
$n$ & DOWs examined & Mean PI & SD of PI
    & Mean PI$/n$ & SD of PI$/n$ \\
\midrule
2  & 3          & 1.333 & 0.471 & 0.6667 & 0.2357 \\
3  & 15         & 1.933 & 0.442 & 0.6444 & 0.1474 \\
4  & 105        & 2.457 & 0.553 & 0.6143 & 0.1381 \\
5  & 945        & 2.981 & 0.540 & 0.5962 & 0.1080 \\
6  & 10,395     & 3.541 & 0.595 & 0.5902 & 0.0992 \\
7  & 135,135    & 4.080 & 0.610 & 0.5829 & 0.0871 \\
8  & 2,027,025  & 4.645 & 0.630 & 0.5807 & 0.0787 \\
9  & 34,459,425 & 5.208 & 0.657 & 0.5787 & 0.0729 \\
\midrule
10 & 50,000     & 5.778 & 0.666 & 0.5778 & 0.0666 \\
11 & 50,000     & 6.354 & 0.689 & 0.5776 & 0.0626 \\
12 & 50,000     & 6.933 & 0.704 & 0.5777 & 0.0586 \\
13 & 50,000     & 7.531 & 0.715 & 0.5793 & 0.0550 \\
14 & 50,000     & 8.124 & 0.733 & 0.5803 & 0.0524 \\
15 & 50,000     & 8.719 & 0.743 & 0.5813 & 0.0495 \\
16 & 50,000     & 9.321 & 0.755 & 0.5826 & 0.0472 \\
17 & 50,000     & 9.929 & 0.768 & 0.5841 & 0.0452 \\
18 & 50,000     & 10.547 & 0.776 & 0.5859 & 0.0431 \\
19 & 50,000     & 11.161 & 0.792 & 0.5874 & 0.0417 \\
20 & 2,000,000  & 11.777 & 0.804 & 0.5888 & 0.0402 \\
21 & 1,000      & 12.433 & 0.806 & 0.5920 & 0.0384 \\
22 & 1,000      & 13.016 & 0.811 & 0.5916 & 0.0369 \\
23 & 1,000      & 13.669 & 0.821 & 0.5943 & 0.0357 \\
24 & 1,000      & 14.284 & 0.854 & 0.5952 & 0.0356 \\
\bottomrule
\end{tabular}
\end{table}

\begin{figure}[htbp]
    \centering

    \begin{subfigure}{0.65\textwidth}
        \centering
        \includegraphics[width=\textwidth]{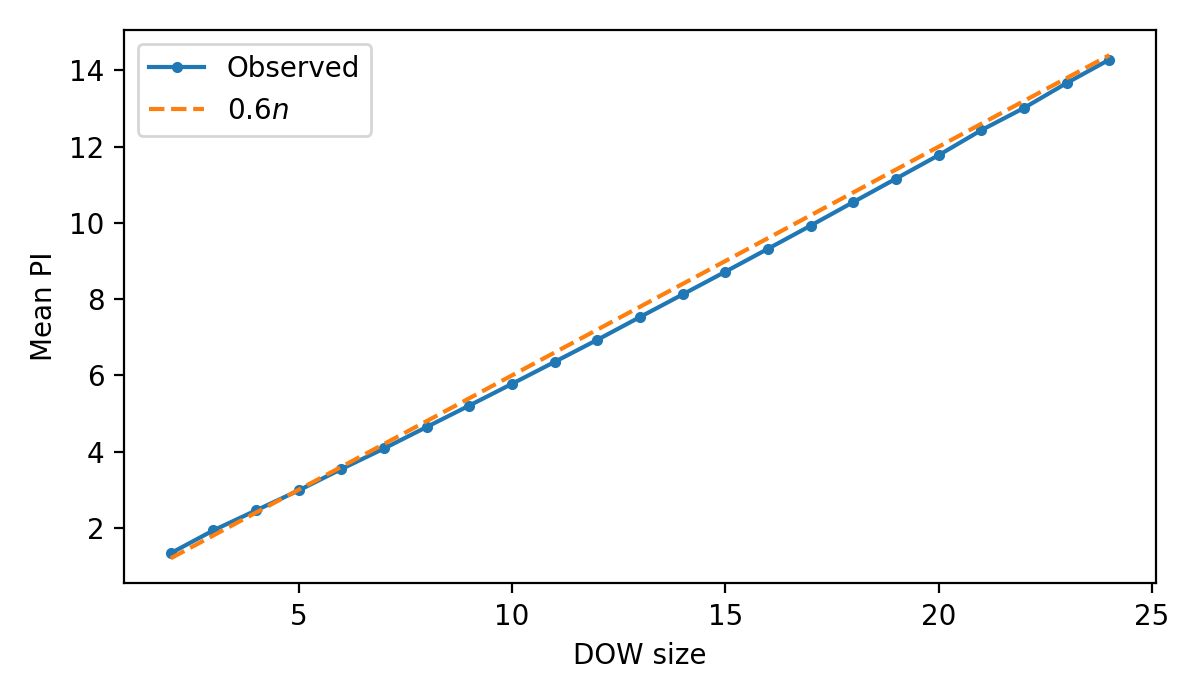}
        \caption{Mean pattern recurrence index.}
    \end{subfigure}

    \medskip

    \begin{subfigure}{0.48\textwidth}
        \centering
        \includegraphics[width=\textwidth]
            {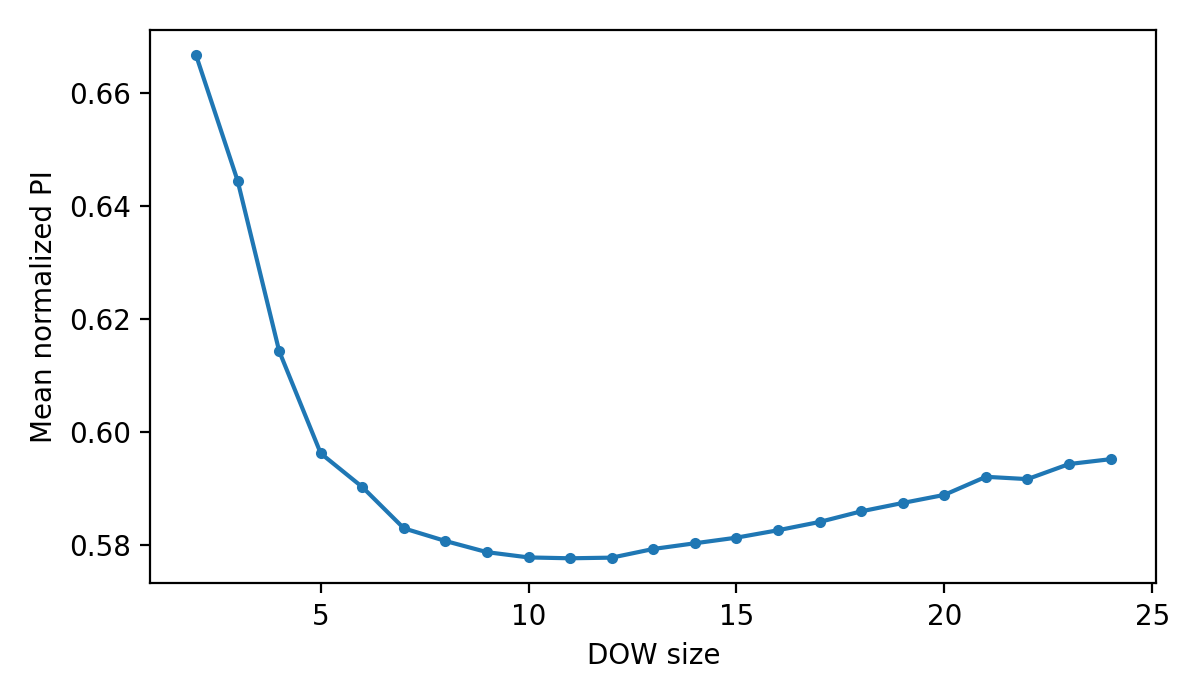}
        \caption{Mean normalized pattern recurrence index.}
    \end{subfigure}
    \hfill
    \begin{subfigure}{0.48\textwidth}
        \centering
        \includegraphics[width=\textwidth]
            {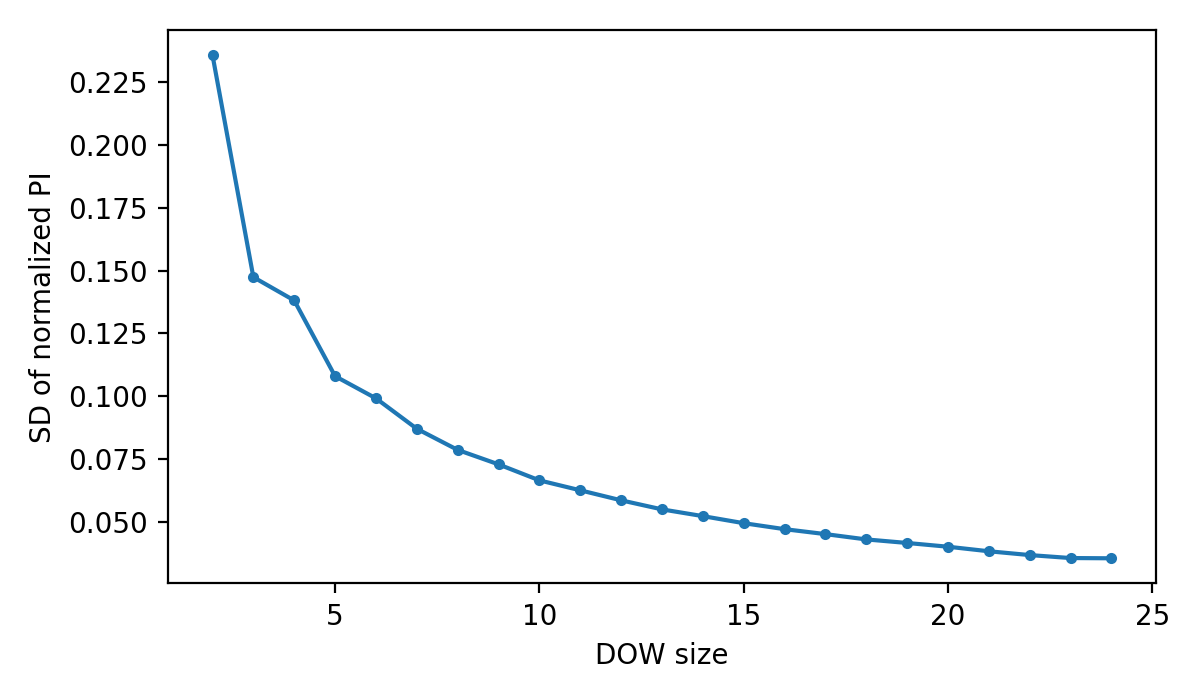}
        \caption{Standard deviation of the normalized
        pattern recurrence index.}
    \end{subfigure}

    \caption{Observed means and relative dispersion of
    pattern recurrence indices as DOW size increases.}
    \label{fig:pi_trends}
\end{figure}

As seen in Figure~\ref{fig:pi_trends}, the mean pattern recurrence index appears to grow approximately linearly with the size of the DOW. For DOWs of sizes $9$ through $24$, the observed mean of the normalized pattern recurrence index remains between approximately $0.577$ and $0.596$. While the standard deviation of the pattern recurrence index generally increases with the size of the DOW, the standard deviation of the normalized pattern recurrence index decreases over all sizes examined. One possible explanation for this is that as the size of the DOW increases the removal of any individual symbol contributes less to the normalized pattern recurrence index. By Lemma~\ref{lem:deletion}, removing both occurrences of a symbol cannot increase the pattern recurrence index. And since removing a single symbol is itself a valid reduction, the pattern recurrence index can decrease by at most one. Thus, the pattern recurrence index is relatively insensitive to the removal of individual symbols.

These computational observations suggest that the pattern recurrence index becomes increasingly concentrated relative to the size of the DOW. While this does not establish an asymptotic result, it motivates further investigation into the expected value and variance of the pattern recurrence index of a uniformly chosen DOW.

\subsection{Greedy reductions}
To evaluate the performance of the greedy algorithm, we consider two quantities. Given a collection of $N$ DOWs $w_1,\ldots,w_N$, we define the proportion of optimal greedy runs by
\[
    p_{\mathrm{opt}}
    =\frac{1}{N}\sum_{i=1}^{N}
    \mathbf{1}_{\{G(w_i)=\PI(w_i)\}},
\]
where $\mathbf{1}$ denotes the indicator function. We also consider the mean number of additional reductions performed by the greedy algorithm,
\[
    \Delta
    =\frac{1}{N}\sum_{i=1}^{N}
    \left(G(w_i)-\PI(w_i)\right).
\]

\begin{figure}[htbp]
    \centering

    \begin{subfigure}{0.48\textwidth}
        \centering
        \includegraphics[width=\textwidth]
            {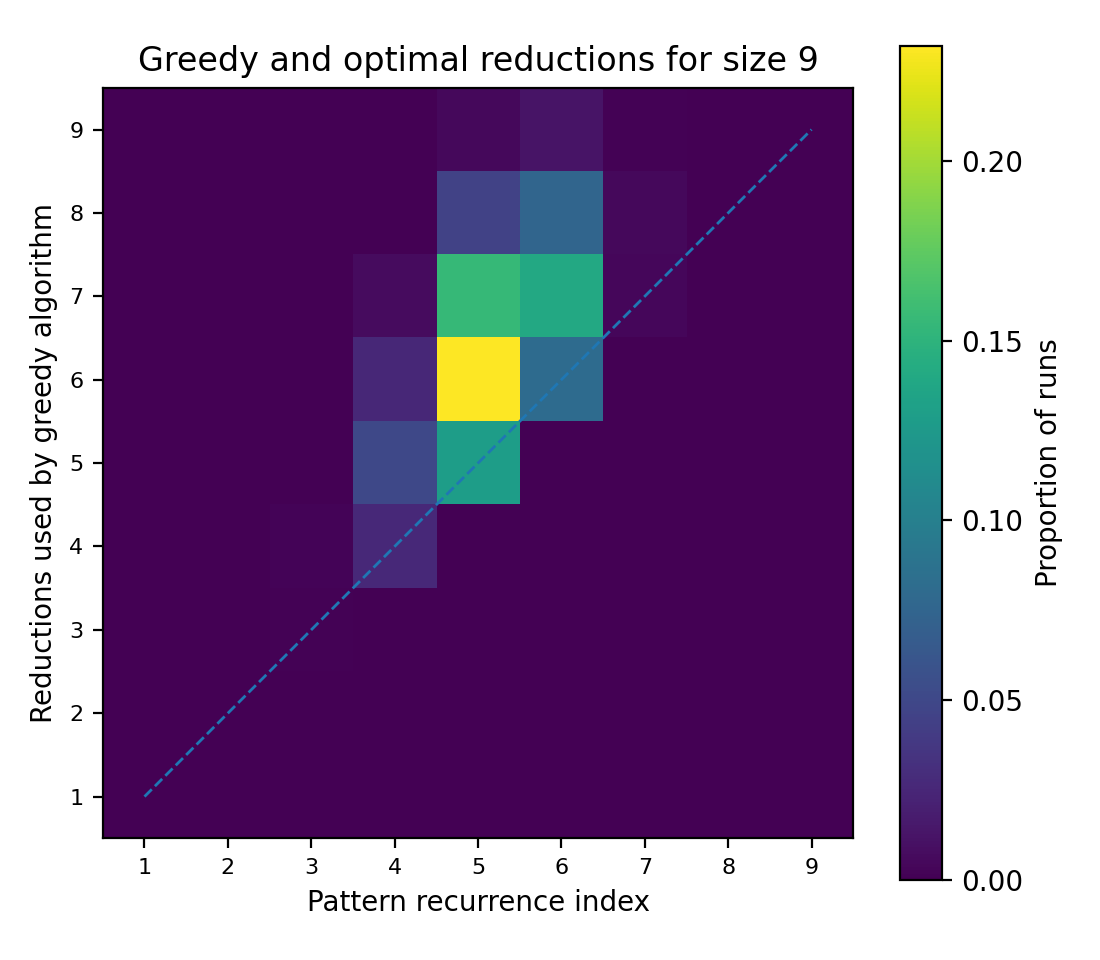}
        \caption{$n=9$.}
    \end{subfigure}
    \hfill
    \begin{subfigure}{0.48\textwidth}
        \centering
        \includegraphics[width=\textwidth]
            {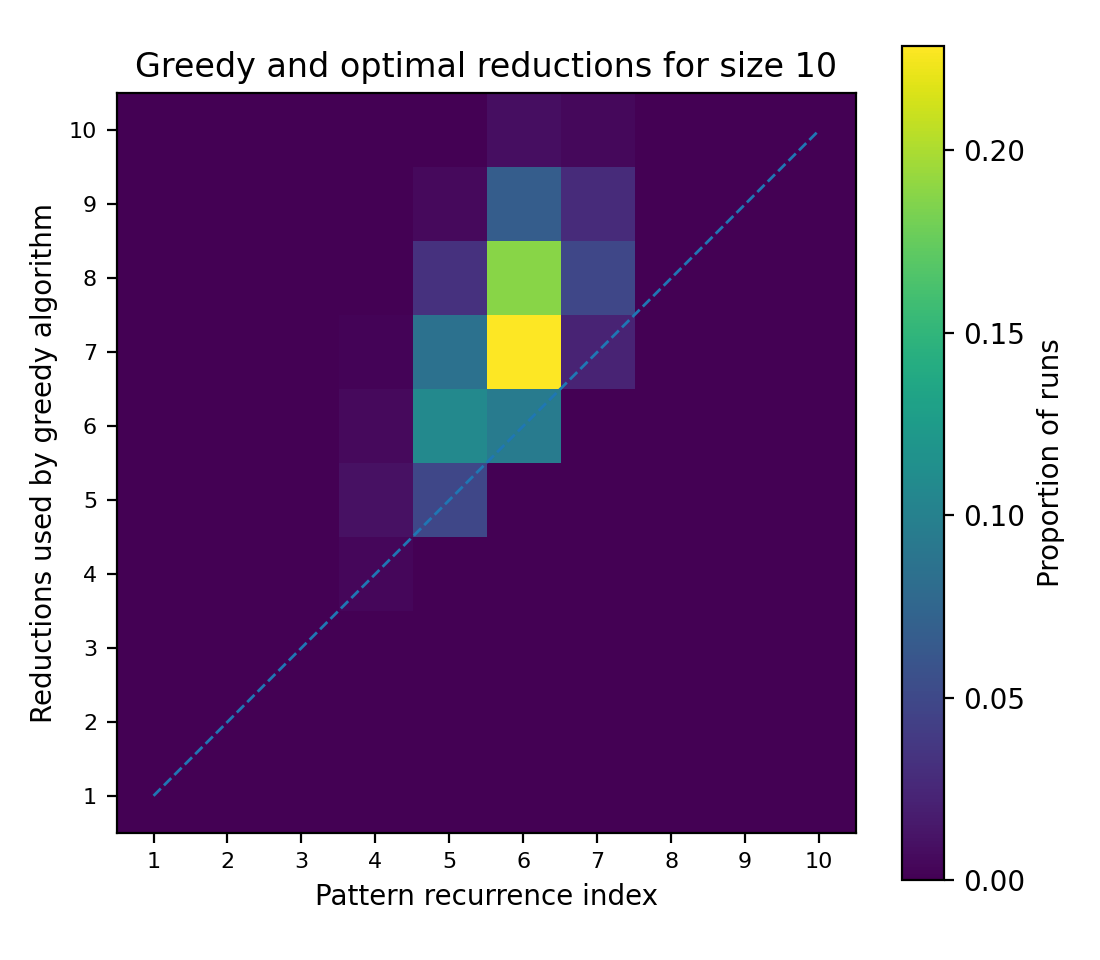}
        \caption{$n=10$.}
    \end{subfigure}

    \medskip

    \begin{subfigure}{0.48\textwidth}
        \centering
        \includegraphics[width=\textwidth]
            {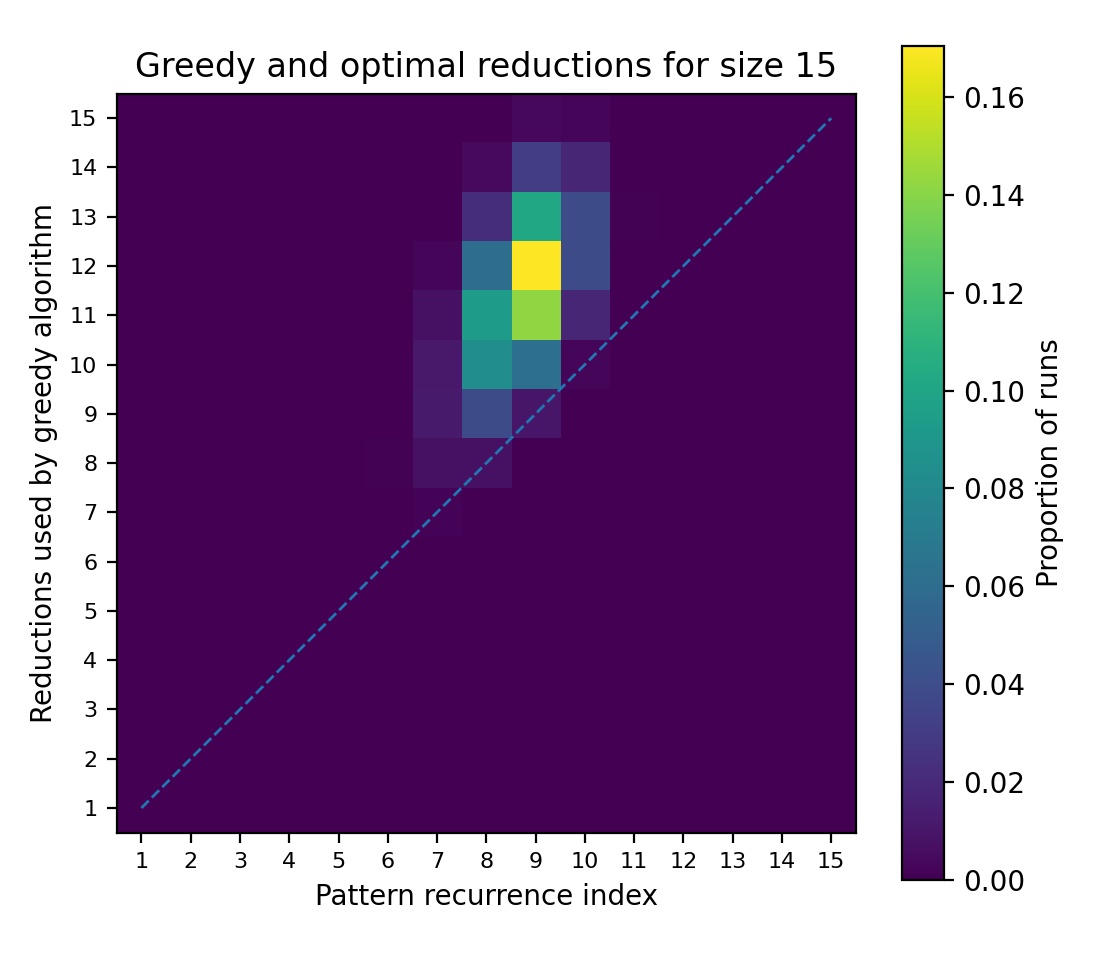}
        \caption{$n=15$.}
    \end{subfigure}
    \hfill
    \begin{subfigure}{0.48\textwidth}
        \centering
        \includegraphics[width=\textwidth]
            {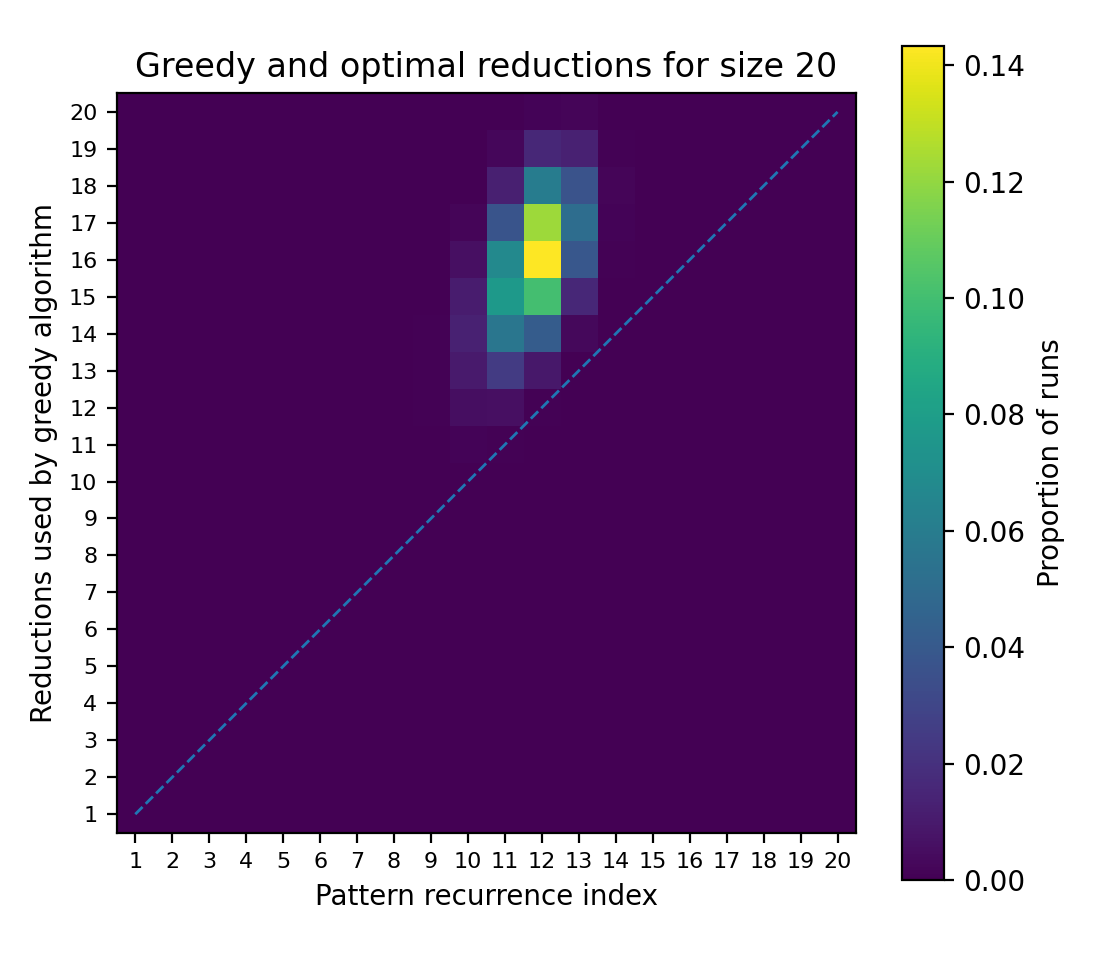}
        \caption{$n=20$.}
    \end{subfigure}

    \caption{Comparison of the pattern recurrence index and the number of reductions performed by the randomized greedy algorithm. Color indicates the proportion of observations corresponding to each combination. The dashed diagonal indicates optimal greedy reduction sequences.}
    \label{fig:greedy_distributions}
\end{figure}

Figure~\ref{fig:greedy_distributions} compares the pattern recurrence index with the number of reductions performed by the greedy algorithm for DOWs of sizes $9$, $10$, $15$, and $20$. Each cell represents the proportion of observations having the corresponding combination of these two quantities. Cells along the diagonal correspond to optimal greedy reduction sequences, while cells above the diagonal correspond to sequences that require additional reductions.

\begin{table}[htbp]
\centering
\caption{Performance of the randomized greedy algorithm for DOWs of sizes $2$ through $24$.}
\label{tab:greedy_statistics}
\small
\begin{tabular}{rrrrrr}
\toprule
$n$ & Mean PI & Mean $G(w)$ & SD of $G(w)$
    & $\Delta$ & Optimal (\%) \\
\midrule
2  & 1.333 & 1.333 & 0.471 & 0.000 & 100.000 \\
3  & 1.933 & 2.067 & 0.573 & 0.133 & 86.667 \\
4  & 2.457 & 2.638 & 0.678 & 0.181 & 82.857 \\
5  & 2.981 & 3.339 & 0.749 & 0.358 & 67.619 \\
6  & 3.541 & 4.044 & 0.853 & 0.503 & 57.249 \\
7  & 4.080 & 4.803 & 0.920 & 0.722 & 43.326 \\
8  & 4.645 & 5.573 & 1.003 & 0.927 & 33.305 \\
9  & 5.208 & 6.371 & 1.068 & 1.163 & 24.209 \\
\midrule
10 & 5.778 & 7.176 & 1.130 & 1.398 & 17.132 \\
11 & 6.354 & 8.009 & 1.191 & 1.655 & 11.940 \\
12 & 6.933 & 8.846 & 1.246 & 1.913 & 8.216 \\
13 & 7.531 & 9.707 & 1.287 & 2.176 & 5.478 \\
14 & 8.124 & 10.580 & 1.333 & 2.456 & 3.520 \\
15 & 8.719 & 11.450 & 1.374 & 2.731 & 2.242 \\
16 & 9.321 & 12.322 & 1.409 & 3.001 & 1.390 \\
17 & 9.929 & 13.205 & 1.438 & 3.276 & 0.876 \\
18 & 10.547 & 14.120 & 1.475 & 3.573 & 0.510 \\
19 & 11.161 & 15.007 & 1.501 & 3.846 & 0.330 \\
20 & 11.777 & 15.910 & 1.534 & 4.133 & 0.189 \\
21 & 12.433 & 16.853 & 1.625 & 4.420 & 0.200 \\
22 & 13.016 & 17.718 & 1.620 & 4.702 & 0.000 \\
23 & 13.669 & 18.696 & 1.670 & 5.027 & 0.000 \\
24 & 14.284 & 19.547 & 1.690 & 5.263 & 0.000 \\
\bottomrule
\end{tabular}
\end{table}

\begin{figure}[htbp]
    \centering

    \begin{subfigure}{0.48\textwidth}
        \centering
        \includegraphics[width=\textwidth]
            {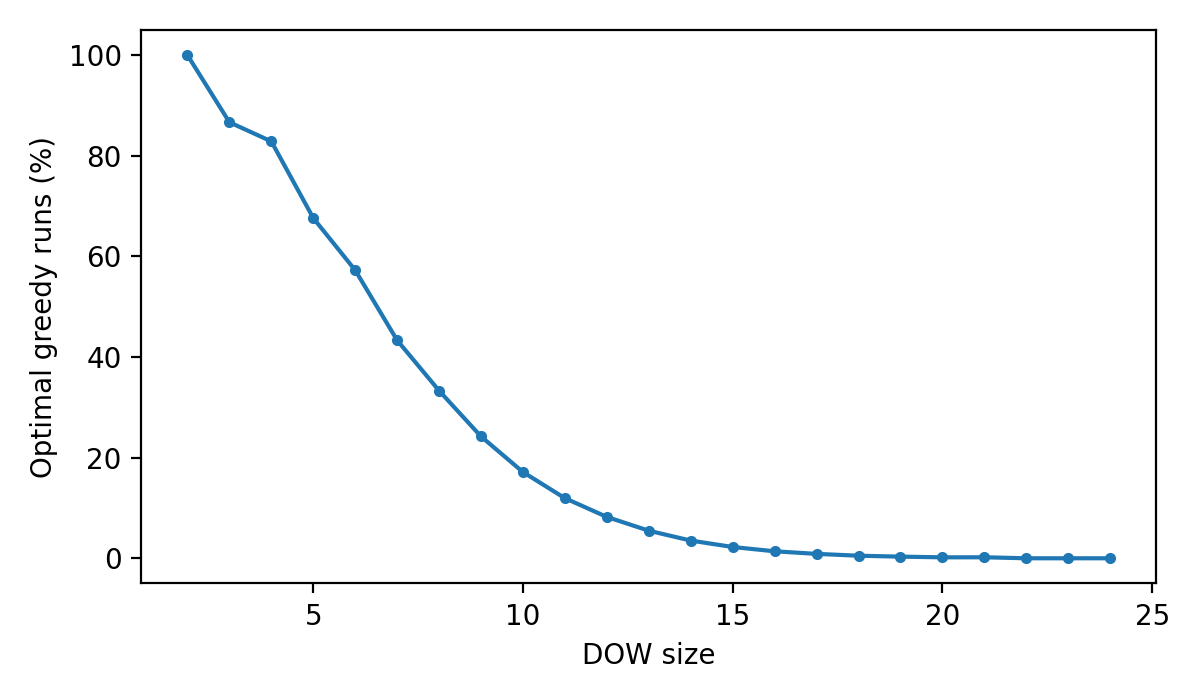}
        \caption{Percentage of optimal greedy runs.}
    \end{subfigure}
    \hfill
    \begin{subfigure}{0.48\textwidth}
        \centering
        \includegraphics[width=\textwidth]
            {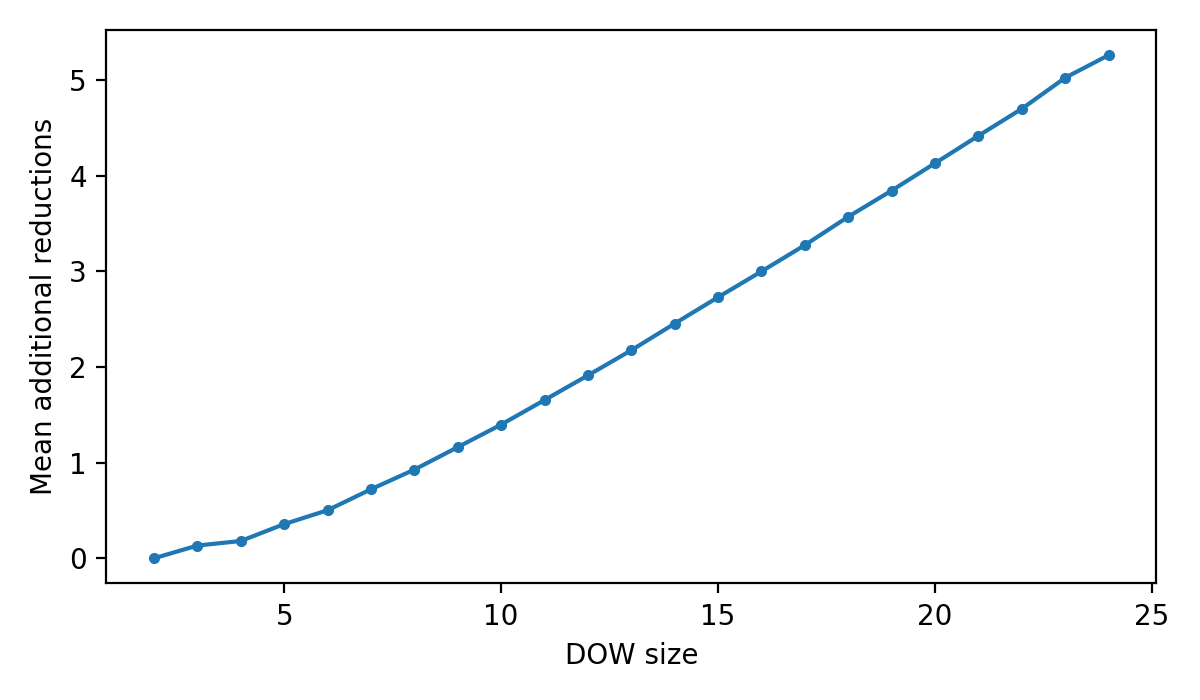}
        \caption{Mean number of additional reductions.}
    \end{subfigure}

    \caption{Performance of the randomized greedy algorithm as the size of the DOW increases.}
    \label{fig:greedy_performance}
\end{figure}

Table~\ref{tab:greedy_statistics} summarizes the performance of the randomized greedy algorithm for DOWs of sizes $2$ through $24$. As the size of the DOW increases, the proportion of greedy runs that produce optimal reduction sequences generally decreases. For DOWs of size $9$, approximately $24.21\%$ of the greedy runs are optimal, compared with $17.13\%$ for size $10$, $2.24\%$ for size $15$, and $0.19\%$ for size $20$. For DOWs of sizes $22$, $23$, and $24$, none of the $1{,}000$ greedy runs for each size produced an optimal reduction sequence. However, the smaller sample sizes for these DOWs limit the conclusions we can draw about the probability of obtaining an optimal sequence. Not only does the greedy algorithm produce optimal reduction sequences less frequently as the size of the DOW increases, but the number of additional reductions it performs also increases on average. For DOWs of size $9$, the greedy algorithm requires approximately $1.16$ additional reductions on average. This increases to approximately $2.73$ for size $15$ and $4.13$ for size $20$.Figure~\ref{fig:greedy_performance} illustrates these relationships across all sizes examined.

Although the greedy algorithm removes as many symbols as possible at each step, doing so does not account for the repeat and return patterns that may form following a reduction. A smaller maximal reduction may allow several of the remaining symbols to form a larger repeat or return pattern, whereas choosing the larger pattern initially may prevent this from occurring. 

\section{An enumerative conjecture}\label{sec:conjecture}

In examining the frequencies of pattern recurrence indices in Table~\ref{tab:distribution}, we observed a relationship among DOWs with pattern recurrence index two. To understand why this relationship might arise, consider constructing such words by reversing the reduction process. Every DOW with pattern recurrence index two can be obtained by inserting a repeat or return pattern into a DOW with pattern recurrence index one. Up to relabeling, there are at most two DOWs of each size with pattern recurrence index one, as such a word must itself be a repeat or return word. To construct a DOW of size $n$, we choose the size of the pattern to insert and the two positions at which to insert its blocks. There are a linear number of choices for the size of the pattern and a quadratic number of choices for the insertion positions. Thus, the number of possible constructions grows at most cubically with $n$. While distinct insertions may produce equivalent DOWs, this motivates a cubic expression. 

\begin{conjecture}\label{conj:two}
For every integer $n\geq3$, the number of leximin DOWs of size $n$ with pattern recurrence index two is
\begin{equation}\label{eq:cubic}
    a_{n,2}=\frac{7}{3}n^3-6n^2-\frac{7}{3}n+10.
\end{equation}
\end{conjecture}

This expression agrees with the observed frequencies $12,54,140,284,500,802,1204$ for sizes $3$ through $9$, respectively.

\section{Conclusion}

In studying the pattern recurrence index of double occurrence words, we have shown that the search for an optimal reduction sequence can be restricted to maximal reductions without sacrificing optimality. This allows us to reduce the search space of an exact algorithm and
compute the pattern recurrence indices of larger DOWs.

Our computational results suggest that the mean pattern recurrence index grows approximately linearly with the size of the DOW. While maximal reductions are sufficient to preserve optimality in an exact search, our investigation of a randomized greedy algorithm shows that the choice of maximal reduction remains important. This motivates the study of other heuristics that account for the patterns that may form following a reduction.

Finally, our enumerative conjecture suggests that there are further structural relationships among DOWs with a fixed pattern recurrence index. We are interested in whether the conjectured expression for words with pattern recurrence index two can be established by characterizing equivalent insertions, and whether similar expressions can be obtained for larger fixed indices. As well, the asymptotic behavior of the mean normalized pattern recurrence index remains an open direction for investigation.

\end{document}